\documentclass[aps,pra,amsmath,amssymb,floatfix,twocolumn,amsmath,superscriptaddress,twocolumn,nofootinbib,tighten,letterpaper]{revtex4-2}
\usepackage[colorlinks,linkcolor=blue,citecolor=blue,urlcolor=blue]{hyperref}
\usepackage{multirow}
\usepackage{subfigure}
\usepackage{color}
\usepackage{mathrsfs}
\usepackage{hyperref}
\usepackage[normalem]{ulem}
\usepackage{bm}
\usepackage{xcolor}

\usepackage{amssymb}
\usepackage{amsmath}

\usepackage{tabularray}

\usepackage{array} 
\newcolumntype{P}[1]{>{\centering\arraybackslash}p{#1}}

\definecolor{RowColor}{rgb}{0.88,1,0.9}

\usepackage{amsfonts, relsize, color, mathtools, physics}
\usepackage{graphics}
\usepackage{graphicx}
\usepackage{subfigure}
\usepackage{color}
\usepackage{comment}

\begin{document}

\title{Bond disorder and vacancies on hyperbolic lattices}

\author{Christopher A. Leong}
\affiliation{Department of Physics, Lehigh University, Bethlehem, Pennsylvania, 18015, USA}

\author{Bitan Roy}
\affiliation{Department of Physics, Lehigh University, Bethlehem, Pennsylvania, 18015, USA}

\date{\today}

\begin{abstract}
The nearest-neighbor tight-binding model on a two-dimensional (2D) hyperbolic $\{10, 3\}$ (Schl\"afli symbol) lattice exhibits an emergent bipartite structure, belonging to the chiral orthogonal (BDI) symmetry class for spinless fermions. Under open boundary conditions, the plaquette-centered $\{10, 3\}$ lattice on a Poincar\'e disk also features a quadratically vanishing density of states (DOS) near zero energy, contrasting with the linear vanishing DOS in the Euclidean honeycomb $\{6, 3\}$ lattice under periodic boundary conditions. Introducing chiral symmetry preserving and sublattice balancing disorder is known to produce a divergent band-center DOS (the Gade singularity) in 2D Euclidean systems. Here, we investigate such a phenomenon in BDI-class hyperbolic $\{10, 3\}$ lattices with bond disorder and vacancies. Extensive numerical calculations of the DOS using the kernel polynomial method reveal a divergence near zero energy, potentially signaling a Gade-like singularity. Regression analyses further indicate consistency with both crossover and asymptotic (Gade-Wegner) scaling forms, although computational limitations prevent definitive confirmation of the latter. Throughout we compare these findings with the ones for the honeycomb lattice.
\end{abstract}

\maketitle


\section{Introduction}~\label{sec:introduction}

The addition of disorder to clean quantum systems can give rise to fascinating phenomena that are absent in pristine materials. From a pragmatic perspective, such investigations are motivated by real-world materials, which inevitably harbor defects that can be modeled through various forms of disorder. Although the multitude of possible disorder types gives rise to a rich landscape of emergent phenomena, their symmetry classification provides a powerful framework for identifying universal properties shared across broad classes of disorder, thereby dramatically reducing the complexity of the problem~\cite{EversMirlin2008, BrouwerWilson2026}.

\begin{figure}[b!]
    \centering
    \includegraphics[width=\linewidth]{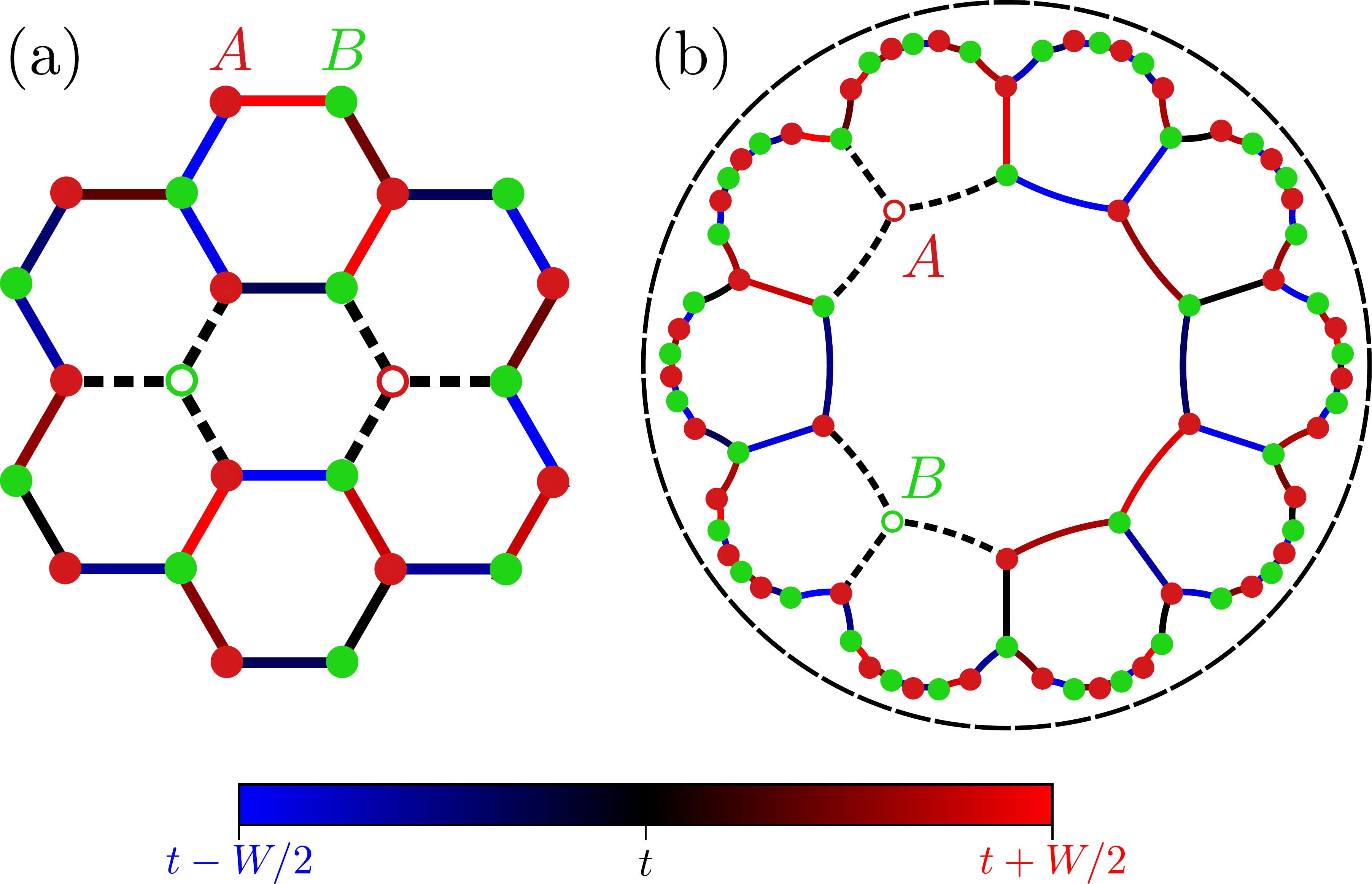}
    \caption{Schematic representation of disordered (a) honeycomb $\{6, 3\}$ and (b) hyperbolic $\{10, 3\}$ lattices with spin-independent nearest-neighbor hopping of amplitude $t$ in the pristine setup, where the sublattices are labeled by red ($A$) and green ($B$) markings on the sites. With bond disorder of strength $W$, all sites remain intact, but the hopping amplitudes are randomly modified within the range $[t-W/2, t+ W/2]$, drawn from a uniform box distribution, centered at $t$ (see colored bonds and accompanying color bar). With vacancies, an equal number of $A$ and $B$ sublattice sites are removed from the lattice, shown by hollow circles, and all bonds connected to them are severed, represented by dashed lines. However, hopping amplitude along all the remaining bonds is $t$. The black dashed circle in (b) marks the Poincar\'e disk. These two disorder preserve chiral BDI symmetries.  
    }
    \label{fig:1_schematic_diagram}
\end{figure}

Although symmetries provide a powerful framework for understanding disordered quantum systems, they do not fully determine the resulting universal properties, which can also be critically influenced by geometry. In this regard, hyperbolic lattices, which realize periodic tilings of spaces with constant negative curvature, offer a particularly promising platform for exploring curvature-induced novel phenomena in quantum matter. These lattices are characterized by the Schl\"afli symbol $\{p, q\}$, where $p$ denotes the number of sides of the fundamental polygon and $q$ its coordination number. The condition $(p-2)(q-2)>4$ defines the hyperbolic regime, allowing an infinite variety of realizable tilings~\cite{HypLattice:1, HypLattice:2, HypLattice:3, HypLattice:4, HypLattice:5, HypLattice:6, HypLattice:7, HypLattice:8}. Motivated by such distinctive geometric properties, recent studies have uncovered several intriguing phenomena in disordered two-dimensional hyperbolic lattices, including the Anderson metal-to-insulator transition in the orthogonal symmetry class~\cite{HB:1, HB:2, HB:3, HB:4, HB:5, HB:6}, and the semimetal-to-metal transition in plaquette-centered $\{ 4 m+2,3 \}$ hyperbolic lattices on the Poincar\'e disk under open boundary conditions~\cite{HB:4, HB:6}, where $m \in {\mathbb Z}$ (set of integers).

\begin{figure*}[t!]
    \centering
    \includegraphics[width=\linewidth]{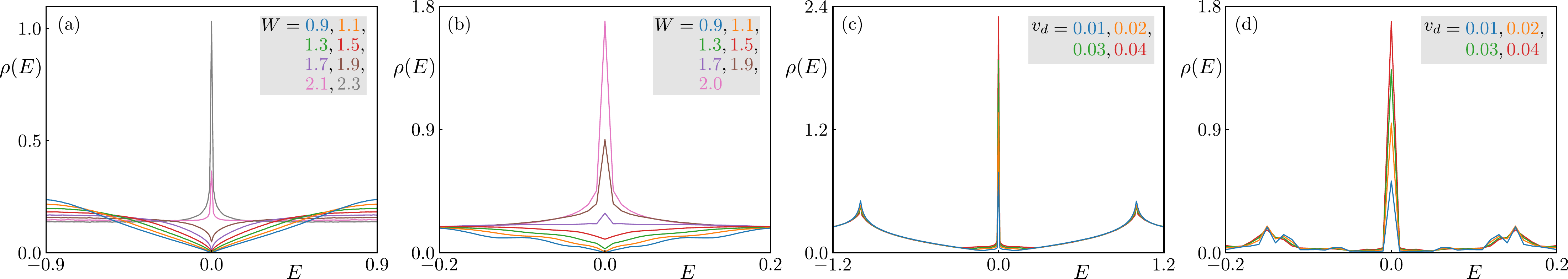}
    \caption{DOS $\rho(E)$, averaged over (typically $20$) disorder realizations for (a) honeycomb and (b) hyperbolic $\{10, 3\}$ lattices at various bond-disorder strengths $W$ (Fig.~\ref{fig:1_schematic_diagram}), as indicated in the legends. At weak disorder, the DOS resembles the characteristic linear [quadratic] scaling near zero energy for the honeycomb [hyperbolic $\{10, 3\}$] lattice. At strong disorder, however, finite spectral weight develops at zero energy, indicative of the Gade singularity. Corresponding results for vacancy disorder (Fig.~\ref{fig:1_schematic_diagram}), introduced while preserving BDI symmetries and equal sublattice populations, are shown for (c) the honeycomb and (d) hyperbolic $\{10, 3\}$ lattices at various vacancy concentrations $v_d$, as indicated in the legends. Results are obtained using KPM on the honeycomb [hyperbolic $\{10, 3\}$] lattice with periodic [open] boundary conditions. See Secs.~\ref{sec:bond_disorder} and~\ref{sec:vacancies} for discussions.
    }
    \label{fig:2_dos_all}
\end{figure*}

Motivated by these findings, we investigate the role of curvature in disordered quantum systems belonging to the chiral orthogonal or BDI symmetry class of the Altland-Zirnbauer classification~\cite{AZclass}. Specifically, we consider two representative geometries with spin-independent nearest-neighbor tight-binding model: (a) the honeycomb or $\{6, 3\}$ lattice embedded in a flat Euclidean space with periodic boundary conditions, hosting massless Dirac fermions with the iconic linearly vanishing density of states (DOS)~\cite{graphene:RMP}, and (b) the $\{10, 3\}$ hyperbolic lattice, constructed in a plaquette-centered fashion on the Poincar\'e disk with open boundary conditions, which is believed to host Dirac fermions in a space of constant negative curvature, characterized by a quadratically vanishing DOS~\cite{HB:4, HB:6}. Further details of the system specifications are provided in Sec.~\ref{sec:system_specs}.

Our choice of these two geometries is motivated by the expectation that disordered BDI-class systems with equal numbers of sites on the two sublattices exhibit a diverging DOS at zero energy, known as the Gade singularity~\cite{BDI:1, BDI:2}. Furthermore, the vanishing DOS near zero energy (the band center) in both pristine systems provides a particularly suitable lattice-based platform for identifying such singularity through numerical investigations. Specifically, we consider bond disorder and vacancies in these two systems to reach various conclusions, summarized below (Sec.~\ref{subsec:briefsummary}), with their schematic representations being shown in Fig.~\ref{fig:1_schematic_diagram}. It is worth mentioning that the specific case of vacancies on the honeycomb lattice has been considered in the literature, utilizing the stochastic time evolution and data collapse of the generalized inverse participation ratio~\cite{BDI:5}, and the Sturm sequence~\cite{BDI:4}. Here we rely on an alternative numerical approach, named the kernel polynomial method (KPM) to compute DOS~\cite{KPM:RMP} that complements the existing literature on this topic. Such analyses allow us to benchmark the KPM to address this problem, which we employ to investigate the unexplored effects of bond disorder and vacancies in $\{10, 3 \}$ hyperbolic lattices.

\begin{figure*}[t!]
    \centering
    \includegraphics[width=\linewidth]{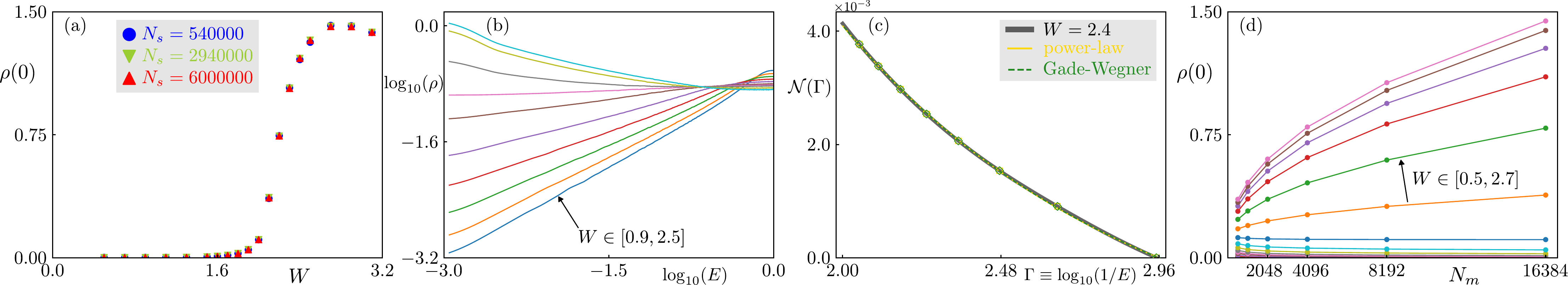}
    \caption{Average DOS $\rho(E)$ obtained using KPM for honeycomb lattices, averaged over $20$ (typically) bond disorder realizations. (a) The average DOS at zero energy, $\rho(0)$, vanishes for weak bond disorder $W$ but becomes finite at strong disorder. Such a behavior remains largely unchanged across three different lattice sizes (see legend). Accordingly, all subsequent results in this figure are obtained for the largest system. (b) Logarithm of the average DOS, $\log_{10}(\rho)$, as a function of $\log_{10}(E)$, evaluated within an energy window above zero energy. Different colored curves correspond to distinct values of $W$, as indicated by the annotation. The apparent vanishing of the average DOS at weak disorder may arise from a small crossover energy scale only below which the signature of the Gade singularity becomes discernible; see Sec.~\ref{sec:bond_disorder} for further discussion. (c) Fits to the integrated average DOS [$\mathcal{N}(\Gamma)$] at fixed $W=2.4$ (black curve) and low energies, showing compatibility with both power-law scaling (yellow curve) and Gade-Wegner scaling (dashed green curve), as described by Eqs.~\eqref{eq:ludwig_integrated} and~\eqref{eq:GW_integrated}, respectively, where $\Gamma=\log_{10}(1/E)$. Yellow squares and green diamonds identify the data points included in the regression analyses for the respective power-law and Gade-Wegner fits. Finite-size effects and intrinsic limitations of KPM prevent access to lower energies, precluding further investigation of the asymptotic scaling behavior. (d) Convergence of the reconstructed average DOS at zero energy with the number of Chebyshev moments $N_m$ retained in the KPM, shown for different values of $W$ (colored curves), as indicated by the annotation. The monotonic increase of the spectral density at zero energy with increasing $N_m$ suggests the formation of a divergent peak at the band center; see Appendix~\ref{app:methods}. For discussions of these results see Sec.~\ref{sec:bond_disorder}.
    }
    \label{fig:3_honeycomb_bond}
\end{figure*}

\subsection{A brief summary of main results}~\label{subsec:briefsummary}

\begin{figure*}[t!]
    \centering
    \includegraphics[width=\linewidth]{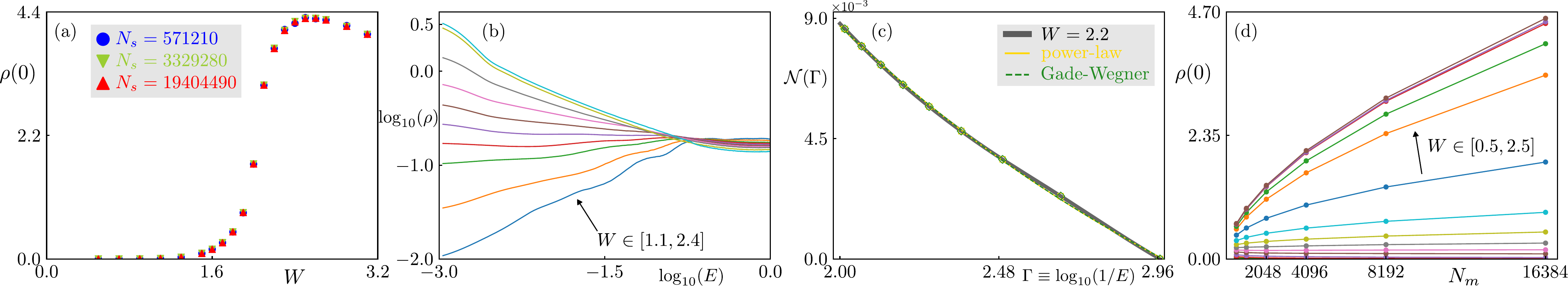}
    \caption{Results analogous to those in Fig.~\ref{fig:3_honeycomb_bond}, average DOS [$\rho(E)$], obtained from $20$ (typically) bond disorder realizations but for the plaquette-centered $\{10, 3\}$ hyperbolic lattice embedded on a Poincar\'e disk with open boundary conditions from KPM. (a) Average DOS at zero-energy $\rho(0)$ as a function of bond disorder strength $W$. A finite $\rho(0)$ emerges only at strong disorder. At weak disorder, its apparent absence may result from a small crossover energy scale lying below the infrared cutoff imposed by finite-size effects. These observations remain consistent across three different lattice sizes (see legend); accordingly, all subsequent analyses are performed exclusively on the largest system. (b) Logarithm of the average DOS, $\log_{10}(\rho)$, as a function of $\log_{10}(E)$ at low energies for different values of $W$ (colored curves). At weak disorder, the average DOS vanishes upon approaching the band center, whereas strong disorder yields a finite $\rho(0)$. These findings corroborate the behavior observed for $\rho(0)$ in panel (a). (c) Fits to the integrated average DOS [$\mathcal{N}(\Gamma)$] at low energies and fixed $W=2.2$ (black curve), demonstrating compatibility with power-law (yellow curve) and Gade-Wegner (dashed green curve) scaling forms, as described by Eqs.~\eqref{eq:ludwig_integrated} and~\eqref{eq:GW_integrated}, respectively, where $\Gamma=\log_{10}(1/E)$. The colored markers identify the data points included in the corresponding regression analyses. The limitations of KPM prevent access to lower energies, precluding a definitive distinction between these two scaling forms. (d) Convergence of the reconstructed zero-energy average DOS with the number of Chebyshev moments $N_m$ retained in the KPM, shown for different values of $W$ (colored curves; see annotation). At strong disorder, $\rho(0)$ continues to increase even for large $N_m$, suggesting the development of a pronounced, possibly divergent, peak at zero energy, consistent with the Gade singularity; see Appendix~\ref{app:methods}. Further discussion of these results is provided in Sec.~\ref{sec:bond_disorder}.
    }
    \label{fig:4_hyperbolic_bond}
\end{figure*}

Here, we summarize the central findings of this work, all of which are based on the scaling of the average DOS, computed numerically using the KPM. First, for the honeycomb lattice with bond disorder (randomization of nearest-neighbor hopping amplitudes across the system), we observe a pronounced accumulation of spectral weight near zero energy, suggestive of the Gade singularity [Figs.~\ref{fig:2_dos_all}(a) and~\ref{fig:3_honeycomb_bond}(a)]. Scaling analysis of the average DOS near zero energy, supported by regression, reveals consistency with both the predicted power-law and Gade-Wegner scaling forms. However, computational limitations prevent us from distinguishing between these two forms [Fig.~\ref{fig:3_honeycomb_bond}(c)]. Applying the same analysis to the bond-disordered hyperbolic $\{10, 3\}$ lattice likewise reveals an accumulation of spectral weight near zero energy, indicative of the Gade singularity. The corresponding regression analysis yields qualitatively similar conclusions regarding the compatibility of the two scaling forms. The results are presented in Figs.~\ref{fig:2_dos_all}(b) and~\ref{fig:4_hyperbolic_bond}. The degree of divergence for the DOS in honeycomb and $\{10,3 \}$ lattices with bond disorder is compared in Fig.~\ref{fig:5_divergence_comparison}.

Next, we consider vacancy disorder on the honeycomb lattice, introduced by randomly removing equal numbers of sites from the two sublattices, thereby preserving the BDI symmetry and the sublattice balance. We find finite spectral weight at zero energy, suggestive of the Gade singularity, while regression analysis reveals consistency with the theoretically predicted crossover from Dyson to Gade-Wegner scaling. These results are presented in Figs.~\ref{fig:2_dos_all}(c) and~\ref{fig:6_honeycomb_vacancy}. The hyperbolic $\{10, 3\}$ lattice exhibits qualitatively similar behavior under vacancy disorder, as shown in Figs.~\ref{fig:2_dos_all}(d) and~\ref{fig:7_hyperbolic_vacancy}: the average DOS remains finite at zero energy, and regression analysis supports a crossover from Dyson scaling (at moderate energies) to asymptotic Gade-Wegner (at small energies) scaling. However, an important caveat applies to both geometries. The observed zero-energy spectral weight may also receive contributions from exact zero-energy modes arising from local sublattice imbalances. Such modes provide an alternative mechanism, distinct from the Gade singularity, that may influence our conclusions. We discuss this issue further in Sec.~\ref{sec:vacancies}. The degree of divergence for the DOS in honeycomb and $\{10,3 \}$ lattices with vacancies is compared in Fig.~\ref{fig:8_divergence_comparison}.

Finally, to elucidate the role of geometry, we compare the fitted crossover scaling forms for the disordered honeycomb and $\{10, 3\}$ lattices [Figs.~\ref{fig:5_divergence_comparison} and~\ref{fig:8_divergence_comparison}]. We restrict this comparison to the crossover regime, as computational limitations preclude a reliable analysis of the asymptotic scaling forms; see Secs.~\ref{sec:bond_disorder} and ~\ref{sec:vacancies} for further discussion. For both bond disorder and vacancies, we find a stronger divergence of the average DOS on the hyperbolic $\{10, 3\}$ lattice than on its Euclidean honeycomb counterpart. This observation suggests a possible curvature-induced enhancement of the diverging band-center DOS in disordered systems belonging to the BDI symmetry class.

\subsection{Organization}~\label{sec:organization}

The remainder of this paper is organized as follows. In Sec.~\ref{sec:system_specs}, we specify the system sizes, geometry, and boundary conditions used in numerical studies. Section~\ref{sec:model} introduces the pristine-system Hamiltonian and the asymptotic scaling form for disordered systems in the two-dimensional BDI symmetry class. Section~\ref{sec:bond_disorder} presents our numerical results for the DOS and its scaling near zero energy upon introducing bond disorder in the honeycomb and hyperbolic $\{10, 3\}$ lattices. Section~\ref{sec:vacancies} extends the analysis to vacancy disorder that preserves sublattice balance, discussing the corresponding results for both geometries. Finally, Sec.~\ref{sec:summary_discussion} summarizes our main findings and discusses potential experimental platforms for testing the predictions. Appendix~\ref{app:methods} provides further details of the numerical methodology.

\section{System Specifications}~\label{sec:system_specs}

All numerical results for the disorder-averaged DOS, defined below, are obtained using the KPM~\cite{KPM:RMP}. We consider two representative bipartite geometries within the framework of nearest-neighbor tight-binding model: the Euclidean honeycomb $\{6, 3\}$ lattice with periodic boundary conditions, which hosts Dirac fermions characterized by a linearly vanishing DOS, and the hyperbolic $\{10, 3\}$ lattice with open boundary conditions, which, when constructed in a plaquette-centered fashion on the Poincar\'e disk, is believed to host Dirac fermions characterized by a quadratically vanishing DOS. The latter identification has so far been based solely on the DOS behavior.

We construct the honeycomb lattice following a graphene flake geometry, starting with a central hexagonal plaquette ($n=1$ generation) and successively adding plaquettes along unpaired edges to obtain higher generations. Once the flake is complete, additional bonds are introduced between edge sites to impose periodic boundary conditions. A similar construction is adopted for the plaquette-centered hyperbolic $\{10, 3\}$ lattice, starting from a central decagon ($n=1$ generation). However, no additional bonds are introduced between edge sites, which have coordination number $2$, as we impose open boundary conditions in such a system.

Unlike its Euclidean counterpart, the hyperbolic lattice exhibits rapid growth in the total number of sites with increasing total generation number ($n_{\rm tot}$). Consequently, the fraction of edge sites, defined as those with coordination number $q=2$, approaches a finite value in the large-system limit. For the $\{10, 3\}$ lattice, this fraction saturates to approximately $0.707$ for $n_{\rm tot}\geq 5$. In this work, we exclusively consider $\{10, 3\}$ hyperbolic lattices with $n_{\rm tot}\geq 7$, ensuring that our systems lie well within the regime where the edge-site fraction has reached its thermodynamic-limit value.

We consider honeycomb lattices with $n_{\rm tot}=300$, $700$, and $1000$, comprising $540000$, $2940000$, and $6000000$ sites, respectively. For the hyperbolic $\{10, 3\}$ lattice, we perform numerical calculations on systems with $n_{\rm tot}=7$, $8$, and $9$, containing $571210$, $3329280$, and $19404490$ sites, respectively.

\section{Model}~\label{sec:model}

We begin with the nearest-neighbor tight-binding Hamiltonian for spinless or spin-polarized fermions,
\begin{equation}~\label{eq:tbham}
    H = \sum\limits_{\langle i,j \rangle} t_{ij} c_i^\dagger c_j + \dots,
\end{equation}
where the summation runs over nearest-neighbor bonds (denoted by angular brackets), $c_i^\dagger$ ($c_j$) is the fermionic creation (annihilation) operator at site $i$ ($j$), and $t_{ij}$ is the real hopping amplitude between sites $i$ and $j$. Both the honeycomb $\{6, 3\}$ and hyperbolic $\{10, 3\}$ lattices are bipartite, motivating the spinor basis ${\bf \Psi}^\top = ({\bf c_A}, {\bf c_B})$, where ${\bf c_{A/B}}$ is an $N/2$-dimensional spinor of fermionic annihilation operators on the $A/B$ sublattice, and $N$ is the total number of lattice sites. The ellipsis in Eq.~\eqref{eq:tbham} accounts for additional hopping terms introduced to impose periodic boundary conditions on the $\{6,3\}$ lattice; no such terms are required for the open boundary conditions in $\{10,3\}$ lattice. Irrespective of the boundary conditions, in this basis, the tight-binding Hamiltonian [Eq.~\eqref{eq:tbham}] takes the matrix form
\begin{equation}~\label{eq:tbham_mat}
    \hat{h}_0 = \begin{pmatrix}
        \mathbf{0} & \mathbf{t}\\
        \mathbf{t^\top} & \mathbf{0}
    \end{pmatrix},
\end{equation}
where $\mathbf{0}$ is an $N/2 \times N/2$-dimensional null matrix, $\mathbf{t}$ is an $N/2\times N/2$ matrix describing nearest-neighbor inter-sublattice hopping, and $\top$ denotes matrix transposition. For simplicity, we set the hopping amplitude to unity throughout. In the absence of disorder, the model belongs to the chiral orthogonal (BDI) symmetry class, preserving time-reversal ($\mathcal{T}$), charge-conjugation ($\mathcal{C}$), and sublattice (chiral) ($S$) symmetries, generated by $\mathcal{T}=\mathbf{I}_{N} {\mathcal K}$, $\mathcal{C}=\Sigma_z {\mathcal K}$, and $S=\Sigma_z$, respectively. Here, $\Sigma_z \equiv\text{diag.}(\mathbf{I}_{N/2}, -\mathbf{I}_{N/2})$, where $\mathbf{I}_{N}$ is the $N$-dimensional identity matrix and ${\mathcal K}$ denotes the complex conjugation.

In the following two sections, we investigate disorder effects in the two lattice geometries while preserving BDI symmetries and equal sublattice populations. Our primary focus is the disorder-averaged DOS, defined as
\begin{equation}~\label{eq:ados}
    \rho_a(E) = \left  \langle \frac{1}{N}  \sum\limits_{j=1}^N \delta(E - E_j) \right \rangle,
\end{equation}
where $N$ is the total number of lattice sites, $\langle \cdots \rangle$ denotes an average over (typically $20$) disorder realizations, and $E_j$ is the $j$th eigenvalue of the Hamiltonian. Further details of the KPM implementation used to compute the average DOS are provided in Appendix~\ref{app:methods}.

We conclude this section by reviewing the established asymptotic scaling form of the DOS in disordered systems belonging to the BDI symmetry class:
\begin{equation}~\label{eq:GW_scale}
    \rho(E) \sim \frac{1}{E}\exp(-c |\ln(t / E)|^{1/x}),
\end{equation}
where $c$ is a nonuniversal fitting parameter and $t$ is the hopping amplitude, which we set to unity. Gade and Wegner originally obtained $x=2$, while subsequent work established $x=3/2$ as the appropriate value~\cite{BDI:3}. The latter scaling form is commonly referred to as modified Gade-Wegner scaling. Hereafter, we drop the qualifier ``modified'' for brevity. To examine such a scaling in our numerical results, we perform regression analysis on the KPM data using the integrated DOS,
\begin{equation}~\label{eq:GW_integrated}
    \mathcal{N}(E) \equiv \int\limits_{0^+}^E \rho(E^\prime){\rm d}E^\prime \sim \Gamma^{1-1/x}e^{-c \Gamma^{1/x}} + \; \mathcal{C}_1
\end{equation}
where $\Gamma \equiv \log_{10}(1/E)$. We set $x=3/2$ in the data analysis of numerically obtained DOS. When performing the regression, we also include another fit parameter which is added to Eq.~\eqref{eq:GW_integrated}, denoted $\mathcal{C}_1$. Here, $\mathcal{C}_1$ accounts for finite-size effects, KPM-related uncertainties, and a low energy cutoff since we compute the integrated DOS starting from a small but finite energy value ($0^+$). These scaling forms provide the basis for analyzing the low-energy behavior of the numerical results presented in the following sections.

\section{Bond Disorder}~\label{sec:bond_disorder}

We first consider real-valued bond disorder, which captures random modulations of the nearest-neighbor hopping amplitudes. In the previously defined spinor basis (${\bf \Psi}$), the bond disorder takes the form [see Eq.~\eqref{eq:tbham_mat}]
\begin{equation}~\label{eq:bond_mat}
    \hat{h}_{\rm bond} = \begin{pmatrix}
        \mathbf{0} & \mathbf{\Delta t}\\
        \mathbf{\Delta t^\top} & \mathbf{0}
    \end{pmatrix},
\end{equation}
where $\mathbf{\Delta t}$ is an $N/2 \times N/2$ real-valued matrix encoding the modifications to the nearest-neighbor hopping amplitudes. Its nonzero elements are independently drawn from a uniform box distribution $[-W/2, W/2]$, with $W$ setting the bond disorder strength. Importantly, adding this disorder to the nearest-neighbor tight-binding Hamiltonian preserves the BDI symmetries.

\begin{figure}[t!]
    \centering
    \includegraphics[width=0.9\linewidth]{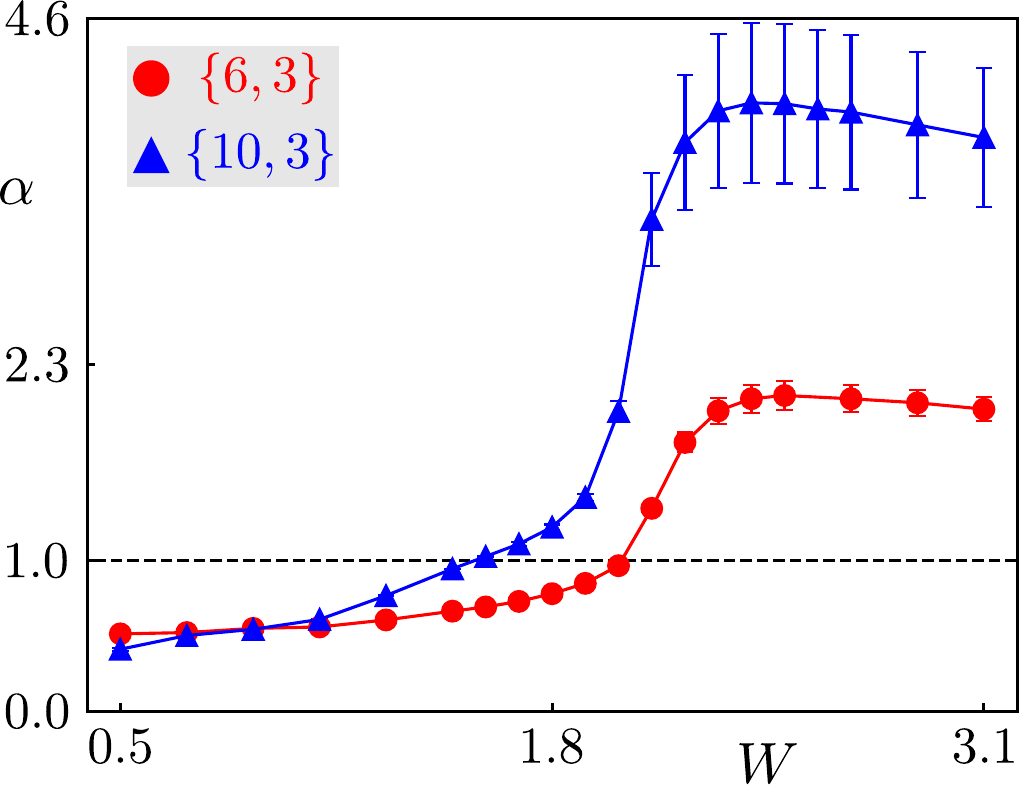}
    \caption{Comparison of the power-law scaling exponent $\alpha$, obtained by fitting the integrated average DOS at low energies for different strengths of bond disorder $W$ in the honeycomb $\{6, 3\}$ and hyperbolic $\{10, 3\}$ lattices (see legends), using the expected scaling form in Eq.~\eqref{eq:ludwig_integrated}. The horizontal black dashed line marks $\alpha=1.0$, separating the divergent ($\alpha>1.0$) from the nondivergent ($\alpha<1.0$) power-law behavior at zero energy. Both systems yield $\alpha<1.0$ at weak disorder, consistent with the previously observed vanishingly small average DOS at zero energy. In contrast, strong disorder produces $\alpha>1.0$ in both systems, signaling a divergent zero-energy average DOS. Notably, the hyperbolic $\{10, 3\}$ lattice exhibits consistently larger values of $\alpha$ than the honeycomb lattice when $\alpha>1.0$, possibly suggesting a curvature-induced stronger divergence at zero energy. Error bars show the standard error of the fit parameter from the regression.
    }
    \label{fig:5_divergence_comparison}
\end{figure}

Before presenting the numerical results, we outline the expected crossover scaling form governing the intermediate-energy regime. For bond disorder, the DOS follows a power-law scaling~\cite{BDI:3, BDI:6}
\begin{equation}~\label{eq:ludwig_scale}
    \rho(E) \sim E^{-1 + \frac{1}{\alpha}},
\end{equation}
where $\alpha \equiv z / d$, with $d$ denoting the spatial dimensionality and $z$ the dynamical critical exponent. Integrating this expression yields the corresponding integrated average DOS,
\begin{equation}~\label{eq:ludwig_integrated}
    \mathcal{N}(E) \sim \alpha E^{1 / \alpha} + \mathcal{C}_2,
\end{equation}
 Importantly, limitations of the KPM impose a low-energy cutoff below which reliable regression analysis is not possible. Consequently, $\mathcal{C}_2$ is introduced as an additional degree of freedom to account for this finite low energy cutoff, representing where we start the integration to compute the integrated DOS, as well as finite-size effects and KPM-related uncertainties.

\begin{figure*}[t!]
    \centering
    \includegraphics[width=\linewidth]{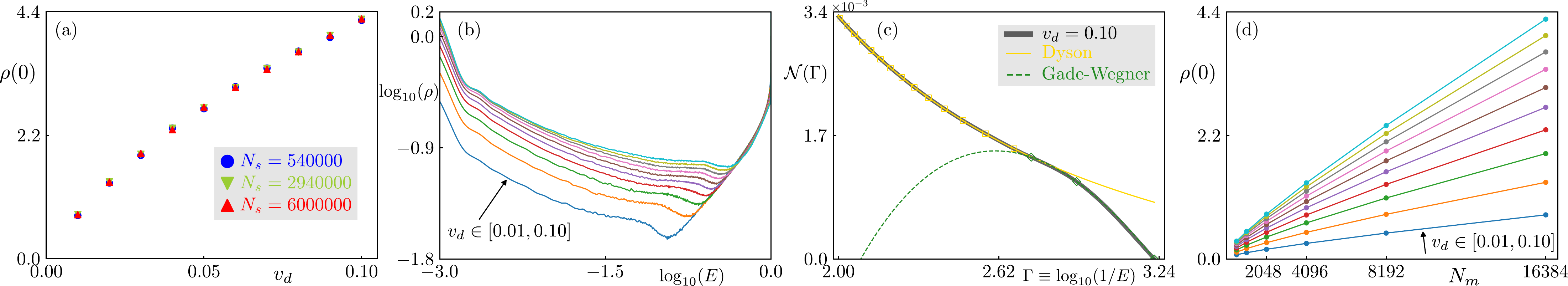}
    \caption{Analysis of the average DOS $\rho(E)$, computed using the KPM and averaged over $20$ (typically) random realizations of vacancies introduced at equal densities ($v_d$) on the two sublattices of the honeycomb lattice. (a) Average DOS at zero energy, $\rho(0)$, as a function of $v_d$, showing increasing spectral weight near zero energy with increasing vacancy concentration. Importantly, the reported $\rho(0)$ may include exact zero-energy modes arising from local imbalances in the numbers of sites on the two sublattices, potentially accounting for its finite value even at very low vacancy concentrations. This behavior remains largely unchanged across different lattice sizes (see legend); accordingly, all subsequent analyses are performed exclusively on the largest system. (b) Average DOS within a narrow energy window above zero energy for different values of $v_d$ (colored curves; see annotation). While the DOS exhibits the characteristic linear vanishing behavior at higher energies, it increases upon approaching zero energy. This observation suggests the emergence of the Gade singularity. However, definitive conclusions require isolating the contribution of exact zero-energy modes arising from local sublattice imbalances. We therefore exercise caution in interpreting these results; see Sec.~\ref{sec:vacancies} for further discussion. (c) Fits to the integrated average DOS at fixed $v_d=0.10$ (black curve), revealing a crossover from Dyson scaling (yellow curve) to Gade-Wegner scaling (dashed green curve), as described by Eqs.~\eqref{eq:dyson_integrated} and~\eqref{eq:GW_integrated}, respectively. Markers of the corresponding colors identify the data points included in the regression analyses. (d) Convergence of the reconstructed average DOS at zero energy with the number of Chebyshev moments $N_m$ retained in the KPM, shown for different vacancy concentrations $v_d$ (colored curves; see annotation). The average DOS at zero energy increases monotonically with $N_m$ for all vacancy concentrations, with the stronger increase occurring at larger $v_d$. This behavior suggests the development of a pronounced, possibly divergent, peak at zero energy, potentially arising from the combined contributions of the Gade singularity and exact zero-energy modes associated with local sublattice imbalances.
     }
    \label{fig:6_honeycomb_vacancy}
\end{figure*}

\subsection{Results}

We begin the discussion of bond disorder with the average DOS obtained for the honeycomb [$\{6,3\}$] lattice from KPM, after averaging over $20$ (typically) disorder realizations, as shown in Fig.~\ref{fig:3_honeycomb_bond}. Given the extensive literature on this subject, this system provides a useful benchmark for validating our KPM calculations before extending the analysis to hyperbolic lattices, discussed shortly.

Focusing on the average DOS at zero energy, we find that its spectral weight remains vanishingly small at weak bond disorder but becomes finite at strong disorder, as shown in Fig.~\ref{fig:3_honeycomb_bond}(a). Although this behavior may suggest a disorder-driven semimetal-to-metal transition, an alternative interpretation arises from the interplay between the disorder-dependent crossover energy scale and finite-size effects. Specifically, the crossover energy below which Gade-Wegner scaling becomes discernible increases with disorder strength, allowing the signature of the Gade singularity to emerge at progressively higher energies~\cite{BDI:2, BDI:3}. However, despite its ability to capture the spectral properties of lattice-regularized Hamiltonians, the KPM is intrinsically constrained by finite system sizes. In particular, a finite lattice has a discrete energy spectrum, resulting in a natural infrared cutoff below which no energy levels are available. Increasing the system size lowers this cutoff, but cannot provide access to arbitrarily small energies. Consequently, at weak disorder, the crossover energy associated with the Gade singularity may lie well below the infrared cutoff, rendering its signature inaccessible even in systems containing $\sim10^6$ sites. This provides a natural explanation for the absence of a discernible finite zero-energy average DOS at weak bond disorder. In contrast, the higher crossover energy at strong disorder brings the Gade singularity within the accessible energy window, accounting for the observed finite spectral weight at zero energy.

We further investigate the zero-energy average DOS, $\rho(0)$, by examining its dependence on the number of Chebyshev moments ($N_m$) retained in the KPM reconstruction, as shown in Fig.~\ref{fig:3_honeycomb_bond}(d). At stronger disorder, $\rho(0)$ increases monotonically with $N_m$. As discussed in Appendix~\ref{app:methods}, this behavior signals a pronounced, possibly divergent, peak in the DOS at zero energy, qualitatively consistent with the Gade singularity. We also note that a similar accumulation of zero-energy states in $\{6, 3\}$ and $\{10, 3\}$ lattices, induced by strain-generated axial magnetic fields, has been reported in the literature~\cite{strain:1, strain:2}, when the nearest-neighbor hopping is modulated smoothly across the system by preserving the underlying three-fold and five-fold rotational symmetries, respectively (not random). Such near zero energy modes can also coexist with the Gade singularity.

\begin{figure*}[t!]
    \centering
    \includegraphics[width=\linewidth]{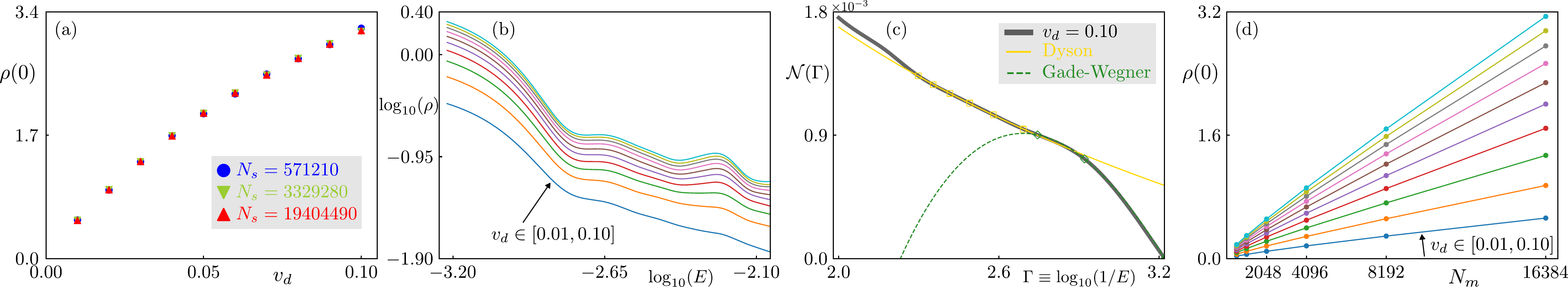}
    \caption{Results analogous to those in Fig.~\ref{fig:6_honeycomb_vacancy}, showing the average DOS $\rho(E)$ obtained using the KPM and averaged over $20$ (typically) random realizations of vacancies introduced at equal densities ($v_d$) on the two sublattices, but for the hyperbolic $\{10, 3\}$ lattice. (a) Average DOS at zero energy, $\rho(0)$, as a function of vacancy density $v_d$, revealing a finite $\rho(0)$ across all sampled vacancy concentrations. As in honeycomb lattices, exact zero-energy modes arising from local sublattice imbalances may contribute to this behavior, although this mechanism has not been explicitly investigated for hyperbolic lattices. These findings remain consistent across three different $\{10, 3\}$ lattice sizes (see legend); accordingly, all subsequent analyses are performed exclusively on the largest system. (b) Average DOS at low energies, showing an increasing trend upon approaching zero energy for all sampled vacancy concentrations, consistent with the behavior of $\rho(0)$ in panel (a). (c) Fits to the integrated average DOS at fixed $v_d=0.10$ (black curve), showing good agreement with Dyson scaling (yellow curve) at intermediate energies and Gade-Wegner scaling (dashed green curve) at low energies, as described by Eqs.~\eqref{eq:dyson_integrated} and~\eqref{eq:GW_integrated}, respectively. Markers of the corresponding colors identify the data points included in the regression analyses. (d) Convergence of the reconstructed zero-energy average DOS, $\rho(0)$, with the number of Chebyshev moments $N_m$ retained in the KPM. The monotonic increase with $N_m$ across all vacancy concentrations (colored curves; see annotation) suggests a pronounced, possibly divergent, peak at zero energy, consistent with the Gade singularity. However, contributions from exact zero-energy modes associated with local sublattice imbalances may also contribute to this behavior. Further discussion of these results is provided in Sec.~\ref{sec:vacancies}.
    }
    \label{fig:7_hyperbolic_vacancy}
\end{figure*}

We next examine the low-energy scaling of the integrated average DOS at a representative strong disorder $W=2.4$, as shown in Fig.~\ref{fig:3_honeycomb_bond}(c). Our numerical results are compatible with both predicted scaling forms. However, limitations of the KPM prevent access to sufficiently low energies to distinguish between Gade-Wegner scaling [Eq.~\eqref{eq:GW_integrated}], operative at lower energies and power-law scaling [Eq.~\eqref{eq:ludwig_integrated}] seen over intermediate energies. Further details of this computational limitation are provided in Appendix~\ref{app:methods}. Having benchmarked our calculations on the honeycomb lattice, we now turn to the average DOS of the hyperbolic $\{10, 3\}$ lattice, obtained by averaging over $20$ (typically) disorder realizations, as shown in Fig.~\ref{fig:4_hyperbolic_bond}.

We begin by examining the average DOS at zero energy, $\rho(0)$, shown in Fig.~\ref{fig:4_hyperbolic_bond}(a). It remains vanishingly small at weak bond disorder but becomes finite at strong disorder. The absence of a discernible zero-energy contribution at weak disorder may arise because the associated crossover energy scale lies below the finite-size infrared cutoff discussed above. To further probe the zero-energy spectral weight, we examine the convergence of $\rho(0)$ with the number of Chebyshev moments, $N_m$, used in the KPM reconstruction. As shown in Fig.~\ref{fig:4_hyperbolic_bond}(d), $\rho(0)$ does not saturate at strong disorder but instead increases monotonically with $N_m$. This behavior indicates a sharp accumulation of spectral weight near the band center, consistent with the emergence of the Gade singularity.

Next, for a fixed large $W=2.2$, we fit the integrated average DOS above zero energy to the power-law [Eq.~\eqref{eq:ludwig_integrated}] and Gade-Wegner [Eq.~\eqref{eq:GW_integrated}] scaling forms. The results, shown in Fig.~\ref{fig:4_hyperbolic_bond}(c), reveal consistency with the two scaling forms at intermediate and low energies, respectively. However, owing to the limitations of the KPM calculations [see Appendix~\ref{app:methods}], we cannot access sufficiently low energies to establish whether Gade-Wegner scaling becomes more appropriate than power-law scaling therein.

Further insight into the differences between the two lattice systems can be gained by examining the fitting parameter $\alpha$ in the power-law scaling form, see Eq.~\eqref{eq:ludwig_scale}. For each bond disorder strength, we fit the corresponding integrated average DOS to extract $\alpha$, with the results shown in Fig.~\ref{fig:5_divergence_comparison}. For $\alpha<1.0$, the power-law scaling predicts no divergence, consistent with the vanishing zero-energy average DOS observed in both systems at weak bond disorder. In contrast, strong bond disorder yields $\alpha>1.0$, signaling a diverging DOS at zero energy. Notably, in this regime, the $\{10, 3\}$ lattice consistently exhibits larger $\alpha$ values than the $\{6, 3\}$ (honeycomb) lattice. Since a larger $\alpha$ corresponds to a stronger divergence as the energy approaches zero, we conclude that the divergence associated with zero-energy average DOS is more pronounced in the $\{10, 3\}$ lattice, which can possibly be attributed to the underlying constant negative curvature.

\section{Vacancies}~\label{sec:vacancies}

Having concluded the discussion of bond disorder, we now turn to vacancies, which represent the removal of atoms in a crystal. To model such disorder, sites are randomly eliminated from the lattice, severing all bonds connecting to each of them. Naturally, this reduces the dimension of the Hamiltonian, as well. Generally, this prescription will not preserve equal numbers of $A$ and $B$ sublattice sites, which is required to observe the Gade singularity. In this work, we therefore always restrict ourselves to the case of equal numbers of vacancies on each of the two sublattices (Fig.~\ref{fig:1_schematic_diagram}). Additionally, we do not allow vacancies to reside on the nearest-neighbor or next-nearest-neighbor sites, in order to mitigate the formation of finite clusters. To quantify the strength of this disorder, we define the vacancy density $v_d$, describing the fraction of sites removed from the original lattice. With these constraints in place, the Hamiltonian describing the system is given by [see Eq.~\eqref{eq:tbham_mat}]
\begin{equation}~\label{eq:vacancy_mat}
    \hat{h}_0 \to \hat{h}_{\rm vac} = \begin{pmatrix}
        \mathbf{0} & \mathbf{t_{\rm occ}}\\
        \mathbf{t_{\rm occ}^\top} & \mathbf{0}
    \end{pmatrix},
\end{equation}
where $\mathbf{0}$ is now a $(1-v_d)N/2 \times (1-v_d)N/2$-dimensional null matrix and $\mathbf{t_{\rm occ}}$ is a matrix of the same size describing the nearest-neighbor hopping between the remaining sites in the system.

Finally, we discuss the expected crossover form, which is given by Dyson scaling~\cite{BDI:4}. This is expressed as
\begin{equation}~\label{eq:dyson_scale}
    \rho(E) \sim \frac{1}{E} \left [ \ln \left (\frac{1}{|E|} \right ) \right ]^{-y-1}, 
\end{equation}
where $y$ is a non-universal fitting parameter. Integrating this expression gives the integrated DOS
\begin{equation}~\label{eq:dyson_integrated}
    \mathcal{N}(E) \sim \Gamma^{-y} + \mathcal{C}_3,
\end{equation}
where $\Gamma \equiv \log_{10}(1 / E)$ and $\mathcal{C}_3$ is an additional fitting parameter that accounts for finite-size effects, KPM-related uncertainties, and the finite lower energy bound from which we start integrating from. Next we discuss the numerical results with vacancies in the honeycomb and hyperbolic $\{ 10,3 \}$ lattices.

\begin{figure}[t!]
    \centering
    \includegraphics[width=0.9\linewidth]{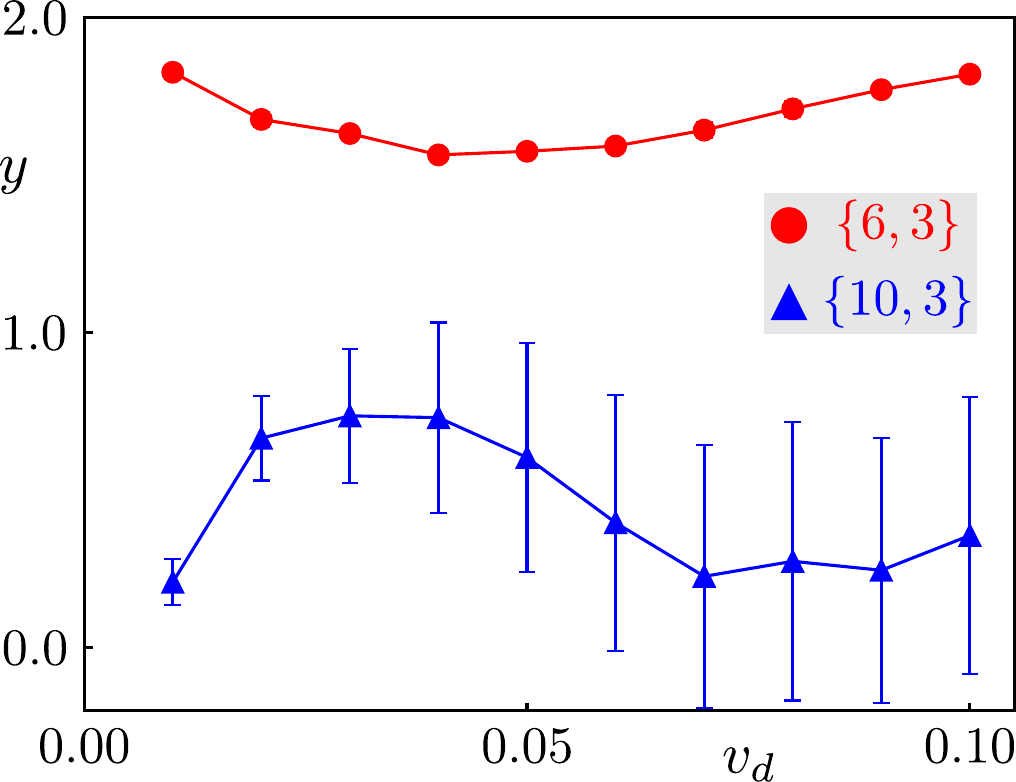}
    \caption{Comparison of the fit parameter $y$ appearing in the Dyson scaling [Eq.~\eqref{eq:dyson_integrated}] for all sampled vacancy densities $v_d$. We observe smaller values of $y$ in the $\{10, 3\}$ system compared to those found for the honeycomb lattice, suggesting a stronger divergence in the former one, similar to the findings with bond disorder [Fig.~\ref{fig:5_divergence_comparison}].  Error bars show the standard error of the fit parameter from the regression.
    }
    \label{fig:8_divergence_comparison}
\end{figure}

\subsection{Results}

We begin with KPM results for the honeycomb lattice to benchmark our calculations against established results in the literature~\cite{BDI:5, BDI:4, BDI:7}. The average DOS at zero energy, obtained after averaging over $20$ (typically) disorder realizations, remains finite for all sampled vacancy densities, see Fig.~\ref{fig:6_honeycomb_vacancy}(a). Such an outcome contrasts with the results for bond disorder, where a finite zero-energy average DOS emerges only at strong disorder. A possible explanation is the presence of exact zero-energy modes arising from local imbalances in the number of vacancies on the two sublattices~\cite{BDI:4}. Such modes would contribute a background spectral weight at zero energy, independent of the Gade singularity. Moreover, unlike the Gade singularity, these modes are unaffected by the finite-size infrared cutoff and therefore remain visible in KPM calculations. To further investigate such a behavior, we examine the dependence of the zero-energy average DOS on the number of moments retained in the Chebyshev polynomial expansion. As shown in Fig.~\ref{fig:6_honeycomb_vacancy}(d), the zero-energy average DOS increases monotonically with the number of moments, providing further evidence for a pronounced, possibly divergent, zero-energy peak arising from the combined contributions of the Gade singularity and zero-energy modes associated with local vacancy imbalances.

Extending this analysis to low, nonzero energies, we find the characteristic linear DOS scaling at higher energies, see Fig.~\ref{fig:6_honeycomb_vacancy}(b). At low energies, however, the average DOS instead increases as the energy approaches zero. Notably, this upturn sets in at progressively higher energies with increasing vacancy density, consistent with an upward shift of the crossover energy scale below which the characteristic diverging DOS sets in.

Focusing on the largest vacancy density of $v_d=0.10$, we perform a regression analysis of the integrated average DOS, as shown in Fig.~\ref{fig:6_honeycomb_vacancy}(c). The results reveal good agreement with the Dyson scaling [Eq.~\eqref{eq:dyson_integrated}] at intermediate energies, followed by a crossover to the Gade-Wegner scaling [Eq.~\eqref{eq:GW_integrated}] at low energies. We also tested the opposite scenario (not shown explicitly), in which Dyson scaling serves as the asymptotic form, as proposed in the literature~\cite{BDI:5}. However, this alternative yields a poor agreement with our data, supporting Gade-Wegner scaling as the asymptotic behavior at low energies.

We now turn to the hyperbolic $\{10, 3\}$ lattice, with results presented in Fig.~\ref{fig:7_hyperbolic_vacancy}. The average DOS at zero energy, obtained by averaging over $20$ (typically) disorder realizations, remains finite for all sampled vacancy densities $v_d$ and increases with increasing $v_d$, as shown in Fig.~\ref{fig:7_hyperbolic_vacancy}(a). This finite zero-energy spectral weight may originate from local sublattice imbalances induced by vacancies, analogous to the mechanism established for honeycomb lattices~\cite{BDI:4}. Whether such a mechanism operates on hyperbolic lattices, however, remains an open question. To further characterize this feature, we examine the zero-energy average DOS as a function of the number of Chebyshev moments used in its KPM reconstruction. As shown in Fig.~\ref{fig:7_hyperbolic_vacancy}(d), the zero-energy average DOS continues to increase sharply with the number of moments, signaling a divergent or, at least, strongly enhanced spectral feature. This behavior is suggestive of a Gade singularity, potentially accompanied by exact zero-energy modes arising from local sublattice imbalances.

We further examine the low-energy scaling of the integrated average DOS for the $\{10, 3\}$ lattice at $v_d=0.10$, as shown in Fig.~\ref{fig:7_hyperbolic_vacancy}(c). At intermediate energies, the numerical data agree well with the Dyson scaling form given by Eq.~\eqref{eq:dyson_integrated}, while at low energies they are consistent with the Gade-Wegner scaling, given by Eq.~\eqref{eq:GW_integrated}. These results suggest that both the $\{6, 3\}$ and $\{10, 3\}$ lattices exhibit the same crossover and asymptotic scaling behavior.

We can further compare the strength of the zero-energy divergence in the two systems by examining the regression fit parameters, using either the crossover Dyson scaling or the asymptotic Gade-Wegner scaling. However, the Gade-Wegner fits for both lattices involve only three data points, as shown in Figs.~\ref{fig:6_honeycomb_vacancy}(c) and~\ref{fig:7_hyperbolic_vacancy}(c). Since the integrated Gade-Wegner scaling form, given by Eq.~\eqref{eq:GW_integrated}, contains three fit parameters, such fits do not offer any meaningful quantitative insight into the relative divergence strengths in honeycomb and hyperbolic $\{10,3 \}$ lattices. Therefore, although the crossover and asymptotic regimes can be qualitatively distinguished, we base our quantitative comparison on the Dyson scaling fits.

Performing this regression analysis for each vacancy density, we extract the exponent $y$ in the Dyson scaling form [Eq.~\eqref{eq:dyson_integrated}]. The results, shown in Fig.~\ref{fig:5_divergence_comparison}(b), reveal consistently smaller $y$ values for the hyperbolic $\{10, 3\}$ lattice than for the honeycomb lattice. Since smaller $y$ corresponds to a stronger divergence near zero energy, this indicates a more pronounced divergence in the hyperbolic system (possibly due to the underlying curvature), consistent with the trend observed for bond disorder.

\section{Summary and Discussion}~\label{sec:summary_discussion}

To summarize, we have investigated disordered systems in the BDI symmetry class on the honeycomb $\{6,3\}$ and hyperbolic $\{10, 3\}$ lattices, hosting Dirac fermions in flat Euclidean and negatively curved hyperbolic spaces, respectively. By analyzing the average DOS obtained from the KPM, we demonstrate the emergence of a finite spectral density at zero energy, which is absent in the pristine honeycomb lattice with periodic boundary conditions and the plaquette-centered hyperbolic $\{10, 3\}$ lattice on the Poincar\'e disk with open boundary conditions. While our honeycomb results are consistent with established literature, employing a Sturm sequence approach~\cite{BDI:4}, those for the hyperbolic lattice reveal a Gade-like singularity at zero energy, suggesting that such spectral features can universally persist despite the underlying curvature.

Our analysis of the average DOS further reveals scaling behavior consistent with the crossover and asymptotic forms established for disordered two-dimensional BDI systems in Euclidean space. For bond disorder, however, the limitations of KPM prevented us from accessing sufficiently low energies to distinguish between the expected crossover power-law and asymptotic Gade-Wegner scaling forms. In contrast, for vacancy disorder, our regression analysis is consistent with a Dyson-like scaling at intermediate energies, followed by a crossover to Gade-Wegner scaling at lower energies. For the honeycomb lattice, these results support Gade-Wegner scaling as the asymptotic form, contributing to the ongoing debate in the literature. Remarkably, similar scaling trends persist on the hyperbolic $\{10, 3\}$ lattice, although their validity in curved space currently lacks field-theoretic support.

Finally, a comparison of the low-energy DOS divergences reveals that the hyperbolic system exhibits a stronger divergence near zero energy than its honeycomb counterpart, irrespective of the type of class-BDI disorder. These findings open unexplored avenues for analytical and field-theoretic investigations of disorder-driven spectral singularities in negatively curved spaces.

Controlled realizations of bond disorder and vacancies on honeycomb $\{6, 3 \}$ and hyperbolic $\{10, 3 \}$ lattices would provide an ideal experimental setting for isolating their respective contributions to the divergent DOS near the band center or zero energy, as well as comparing the strength of these divergences in these two systems. Optical honeycomb lattices offer a promising quantum platform for such a purpose~\cite{Exp:1, Exp:2}: bond disorder can be introduced by randomizing the trapping-laser intensities, while vacancies can be emulated by selectively removing randomly chosen sublattice-compensated ion traps for cold atoms. Designer~\cite{Exp:3} and artificial~\cite{Exp:4, Exp:5} graphene lattices constitute yet another set of systems, where at least vacancies can be introduced selectively to unfold the divergent DOS near the charge neutrality point. Unfortunately, cold-atomic and designer/artificial realizations of hyperbolic lattices remain elusive, although similar engineering protocols for introducing bond disorder and vacancies are, in principle, conceivable.

Alternatively, wave dynamics-based classical metamaterials offer a promising platform for realizing both Euclidean and hyperbolic lattices. In particular, photonic lattices~\cite{Exp:6} and topolectric circuits~\cite{Exp:7} could enable the experimental observation and measurement of disorder-induced divergent DOS in chiral BDI-class systems, as well as a direct comparison of the divergence trends in flat and negatively curved spaces. On photonic lattices bond disorder (vacancies) can be introduced through random coupling between the adjacent photonic waveguides (by removing randomly selected waveguides from complementary sublattices), and on topolectric circuits bond disorder (vacancies) can be implemented through random values of the capacitor and inductor, coupling adjacent electrical nodes (by eliminating randomly selected electrical nodes from opposite sublattices). We are optimistic that the current theoretical investigation would motivate future experiments in this direction.

\acknowledgments 

This work was supported by the NSF CAREER Grant No.\ DMR-2238679 of B.R.\ Portions of this research were conducted on Lehigh University’s Research Computing infrastructure partially supported by NSF Award No.\ 2019035.

\section*{Data availability}

Numerical codes and data used and generated in this work are available in Ref.~\cite{datacode:leong}.

\appendix

\section{Details of kernel polynomial method}~\label{app:methods}

In the main text, we analyze the average DOS obtained using the KPM. In this Appendix, we provide the methodological details underlying these results~\cite{KPM:RMP}. The KPM reconstructs the average DOS through a Chebyshev polynomial expansion, with the moments evaluated using stochastic trace estimation with $12$ random vectors. Since Chebyshev polynomials are mutually orthogonal only over the interval $[-1, 1]$, the Hamiltonian is rescaled to confine its spectrum to this interval. For a spectrum symmetric about zero, such a rescaling takes the form of a rescaled Hamiltonian 
\begin{equation}
    H^\prime = \frac{H}{a},
\end{equation}
where $a$ is approximately (for numerical stability) the half-bandwidth. In practice, $a$ can be determined through Lanczos diagonalization or, as in our calculations, specified a priori. Truncating the Chebyshev expansion introduces Gibbs oscillations, which we suppress using the Jackson kernel. Such a filtering, however, broadens the individual energy levels, with a characteristic scale given by
\begin{equation}~\label{eq:kpm_broadening}
    \Delta E \sim \frac{\pi a}{N_m},
\end{equation}
where $\Delta E$ is the characteristic energy broadening and $N_m$ is the number of Chebyshev moments retained.

\begin{figure}[t!]
    \centering
    \includegraphics[width=0.9\linewidth]{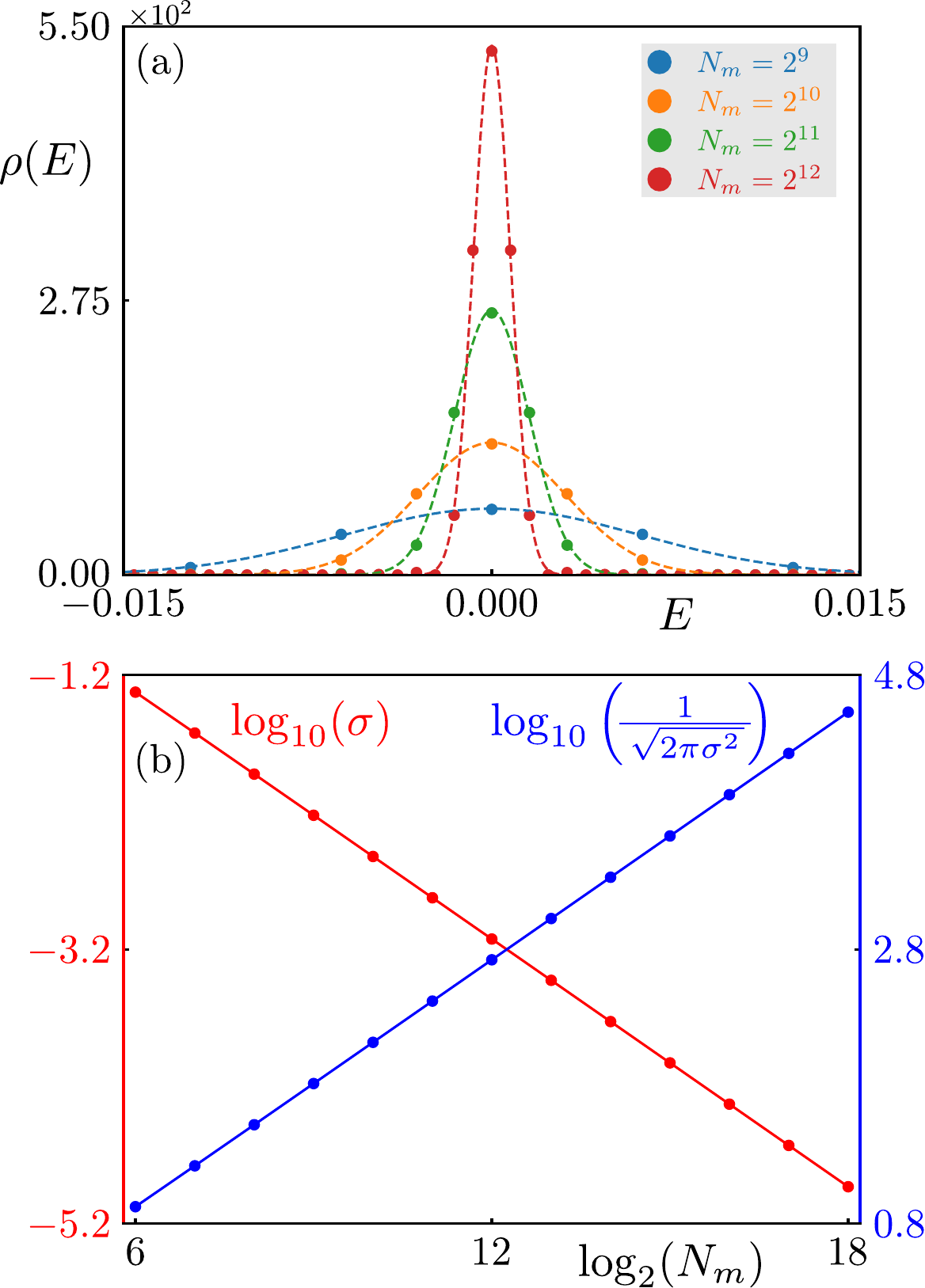}
    \caption{KPM applied to a $50000 \times 50000$ null matrix with a Dirac delta peak at zero energy. (a) Reconstructed DOS $\rho(E)$ within a narrow energy window centered at zero energy for different numbers of Chebyshev moments $N_m$ (see legend). Colored markers represent the results obtained using the KPM, while dashed curves show Gaussian fits. Increasing $N_m$ progressively improves the reconstruction of the expected Dirac delta peak. However, even for $N_m = 2^{12}$, the exact peak shape remains unresolved. This behavior persists for larger $N_m$ (not shown). (b) Log-log plots of the standard deviation $\sigma$ (red) and peak amplitude $(2\pi \sigma^2)^{-1/2}$ (blue), extracted from the Gaussian fits, as functions of $N_m$. As expected for a Dirac delta peak, increasing $N_m$ progressively reduces the standard deviation while enhancing the peak amplitude.
    }
    \label{fig:appendix_gaussian}
\end{figure}

The error associated with such a broadening is typically assessed through a convergence test, in which an observable is expected to saturate as the number of moments increases. However, for a divergent peak in the DOS, its signature is a monotonically increasing peak height with increasing number of moments. This behavior can be understood qualitatively as follows. Consider an isolated flat band, which can be represented by a Dirac delta function. A KPM calculation using the Jackson kernel broadens this delta function into an approximately Gaussian profile, with $(\Delta E)^2$ playing the role of the variance~\cite{KPM:RMP}. Increasing the number of moments progressively narrows the peak, driving it toward the exact Dirac delta function. Since this limit is attained only for an infinite number of moments, the peak height continues to increase with the number of moments. An illustrative demonstration of this behavior for a null matrix, whose DOS consists of a Dirac delta function at zero energy, is presented in Fig.~\ref{fig:appendix_gaussian}. Similar behavior arises for sharp but finite spectral features, although in this case the peak height eventually saturates when a sufficiently large number of moments resolves it. In practice, however, resolving such sharp features may require an impractically large number of moments. Consequently, distinguishing a genuinely divergent peak from a large but finite one is often infeasible.

An important nuance concerns the statistical independence of sampled data points. Since KPM reconstructs the DOS of a Hamiltonian through a Chebyshev polynomial expansion, it allows the DOS to be evaluated at arbitrary energies. However, owing to the broadening effect discussed above, data points separated by less than $\Delta E$ are necessarily correlated and thus not statistically independent. This consideration is particularly important for the regression analyses presented throughout the main text. Accordingly, we sample only a sparse subset of data points for each regression, with an energy spacing of $\Delta E$ and the lowest sampled energy fixed at $\Delta E$.

An additional precaution is necessary when comparing KPM results, as the height of a sharp spectral feature is highly sensitive to the broadening scale, which depends on $N_m$ and $a$ [see Eq.~\eqref{eq:kpm_broadening}]. When $a$ is identical across different KPM calculations, using the same $N_m$ ensures equal broadening and thus allows a direct comparison of peak heights. However, when $a$ differs, the number of moments must be adjusted to prevent differences in peak heights from arising solely from unequal broadening. This issue is particularly relevant to our study of bond disorder, where increasing disorder broadens the bands and necessitates a larger $a$. Accordingly, the number of moments must be rescaled across different disorder strengths $W$ to maintain a consistent broadening scale. Specifically, for two KPM calculations with disorder strengths $W_1 < W_2$, we impose
\begin{equation}~\label{eq:equal_broadening_restrict}
    N_{m,2} \approx N_{m,1} \frac{a_2}{a_1},
\end{equation}
where $N_{m,1}$ ($N_{m,2}$) and $a_{1}$ ($a_{2}$) denote the number of moments and the associated half-bandwidth for the calculation at bond disorder strength $W=W_{1}$ ($W=W_{2}$). In practice, we take the largest bond disorder strength to be $W_2$ and rescale the number of moments for all other calculations according to Eq.~\eqref{eq:equal_broadening_restrict}.


\end{document}